\documentclass[%
 reprint,
superscriptaddress,
showkeys,
 amsmath,amssymb,
 aps,
pre, 
longbibliography,
]{revtex4-2}

\usepackage{graphicx}% Include figure files
\usepackage[caption=false]{subfig} %?
\usepackage{mathtools}

\usepackage{float}
\usepackage{mathrsfs}
\usepackage{dcolumn}% Align table columns on decimal point
\usepackage{bm}% bold math

\usepackage[dvipsnames]{xcolor}

\newcommand{\ee}{\end{equation}} 
\newcommand{\be}{\begin{equation}}

\usepackage[mathscr]{euscript}

\usepackage{xcolor}  

\usepackage{tcolorbox}
\usepackage{comment}
\usepackage{float}

\makeatletter
\newsavebox{\@brx}
\newcommand{\llangle}[1][]{\savebox{\@brx}{\(\m@th{#1\langle}\)}%
  \mathopen{\copy\@brx\kern-0.5\wd\@brx\usebox{\@brx}}}
\newcommand{\rrangle}[1][]{\savebox{\@brx}{\(\m@th{#1\rangle}\)}%
  \mathclose{\copy\@brx\kern-0.5\wd\@brx\usebox{\@brx}}}
\makeatother

\begin{document} 

\preprint{APS/123-QED}

\title{Localization transitions from closed-loop sensing of active agents}

\author{Kristian St\o{}levik Olsen}
\thanks{\textit{Correspondence: olsen@pks.mpg.de}}
\affiliation{Max Planck Institute for the Physics of Complex Systems, N\"othnitzer Stra{\ss}e 38, 01187 Dresden, Germany}

\author{Mitsusuke Tarama}
\affiliation{Department of Physics, Kyushu University, Fukuoka 819-0395, Japan}

\author{Hartmut L\"{o}wen}
\affiliation{Institute for Theoretical Physics II - Soft Matter, Heinrich Heine University Düsseldorf, D-40225 Düsseldorf, Germany}

\begin{abstract}
How accurately must an agent sense its environment to remain localized or successfully evade another agent? We investigate this question using particles that { through sensing and non-reciprocal interactions} adapt their self-propulsion to pursue or evade one another, and show that their localization phases depend qualitatively on the nature of sensing noise. While Gaussian sensing noise leads to Gaussian stationary states, a simple model of intermittent sensing, in which measurements are driven by Poissonian noise, gives rise to qualitatively distinct, non-Gaussian localization behaviors. In particular, varying sensing accuracy drives transitions between strongly localized, weakly localized, and delocalized regimes: the first admits a steady state with finite interparticle variance, the second a steady state with divergent variance, and the third no steady state at all. These results demonstrate that sensing limitations do not merely introduce quantitative corrections to dynamics, but can fundamentally alter the behavior of information-driven active systems.
\end{abstract}

\maketitle

%%%%%%%%%%%%%%%%%%%%%%%%%%%%%%%%%
%%%%%%%%%%%%%%%%%%%%%%%%%%%%%%%%%

Recent years have seen growing interest in active systems that are driven out of equilibrium not only through the consumption and dissipation of energy, but also through the processing of information. While a wide range of phenomena have been explored in conventional active matter, sensing, learning, and information processing offer new ways to connect active systems to living organisms and their technological counterparts, such as autonomous robots \cite{teVrugt2026artificial,iyer2026emergent,janzen2026active,baulin2025intelligent,kaspar2021rise,tsang2020roads,tkavcik2016information}. Understanding how realistic sensing constraints, including measurement errors and time delays, affect the behavior of such systems is therefore of considerable interest \cite{mattingly2021escherichia,mattingly2026coli}. Incorporating these effects into theoretical models can help capture aspects of real-world sensing that are often idealized or neglected, thereby narrowing the reality gap between modeled scenarios and the behavior of physical systems \cite{jakobi1995noise,aljalbout2025reality}.

While a large part of active matter has always been concerned with intelligent systems, modeling frameworks are only recently beginning to grapple with notions of intelligence.
This emerging perspective has motivated a surge of research within active matter in recent years, spanning several complementary directions. These include the development of models for navigation, steering and pursuit \cite{negi2025binary,sinha2025optimal,mori2025optimal,goh2022noisy,gassner2023noisy,song2026ornsteinuhlenbeckinformationparticlenew,sahoo2026collectivebehaviorintelligentactive,welker2026accuracycomescostoptimal}, studies of information-theoretic or thermodynamic aspects associated with sensing \cite{PhysRevResearch.2.043222,cocconi2025dissipation,cocconi2026nonequilibrium,rode2024information,olsen2026information,xtjt-rxcj,betancourt2026discrete,hou2025ornstein,datta2026noiserobustnavigationadaptiverunandtumble}, and the application of methods from machine learning \cite{colabrese2017flow,monderkamp2022active,jacob2025mixing,putzke2023optimal,cichos2020machine,gustavsson2017finding,schneider2019optimal,durve2020learning,nasiri2023optimal,nasiri2024smart,heinonen2025optimal,singh2026homingreinforcementlearning} and kinetic theory \cite{jung2025kinetic,jung2026theory,jung2026collectiveadaptationtimedependenttargets,vansaders2026measurement}. Together, these developments highlight the potential of information-driven active matter while also raising questions about how such behaviors are affected by the imperfections inherent to realistic sensing.

\begin{figure}[t!]
    \centering
    \includegraphics[width=8.66cm]{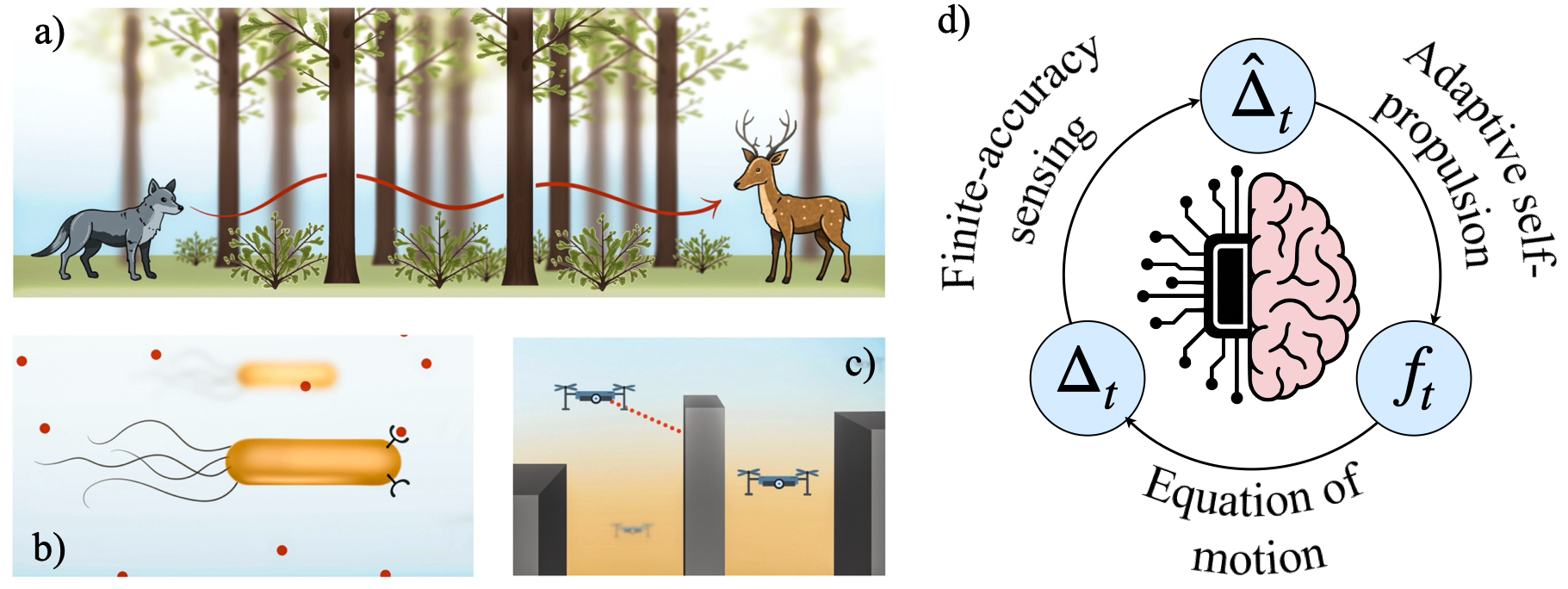}
    \caption{Two intelligent particles uses finite-accuracy sensing to either pursue or evade each other. The inaccuracy of the sensing originates in intermittently available signals. Examples could be predator-prey dynamics is disordered environment where line of sight is broken (panel a), chemotaxis where a cell resides in a dilute chemical landscape and only intermittently receives a signal (panel b), or in robotics where signals can be blocked (panel c). d) The particles estimate their relative position $\Delta_t$ by an estimator $\hat \Delta_t\neq \Delta_t$ subject to finite sensing accuracy, which in return governs a feedback self-propulsion force $f_t(\{\hat \Delta_t\})$ that steer the particle towards the target. The dynamics is governed by closed-loop feedback between the searchers environment and its own dynamics.}
   \label{fig:fig11}
\end{figure}

Active systems often operate in environments where their behaviour depends on their spatial relationship to targets or other agents. Chemotaxis and target pursuit provide natural examples, in which the ability to locate and remain near a relevant region of space is a central task.
Beyond active matter, localization is a widespread phenomenon in physics, taking many distinct forms depending on the underlying system and context. In stochastic dynamics, finite variance has often been used to characterize localization in the past. For example, stationary states in logarithmic confining potentials undergo a transition to divergent variance at sufficiently high temperature, and similar effects are observed for confined Lévy flights \cite{kessler2010infinite,dubkov2008levy,klages2008anomalous}. Stochastic resetting provides another example, where both exponential and power-law stationary distributions have been observed depending on the nature of the resetting rule \cite{evans2011diffusion,evans2020stochastic,falcon2017localization,boyer2019anderson,olsen2023steady,keidar2026localization}. A similar distinction arises in quantum systems: Anderson-localized states are typically associated with exponential wavefunction tails with finite variances, but localization has also been considered for states with algebraic tails \cite{kramer1993localization,deng2018duality}. Across these examples, the existence of a stationary state, the asymptotic decay of its distribution, and the finiteness of its spatial moments need not coincide, and provide distinct notions of localization.

Here we demonstrate that simply through variable sensing accuracy in an active pursuit problem, several classes of localization and transitions among them can arise. This provides a minimal setting in which different notions of localization can be controlled by an explicit information-processing mechanism, showcasing the importance of limited sensing quality beyond quantitative corrections.

The system we consider is composed to two particles that both are able to sense each other. We will for the sake of simplicity assume that the sensing is reciprocal, meaning the two particles sense each other in the same way, even though the dynamics may be non-reciprocal. This includes predator-prey systems where sensing is impeded by the same disordered environment, chemotaxis in sparse chemical landscapes, and robotic systems where the signal transmitted between pairs of agents is impeded by building or obstacles, as shown in Fig. (\ref{fig:fig11}). For the agents to be able to adapt their behavior to each others locations, they must have information regarding their relative positions. The true particle separation we denote as $\bm{\Delta}_t= \bm{x}_t^{(1)} - \bm{x}_t^{(2)}$, where $\bm{x}^{(1)}_t$ and $\bm{x}^{(2)}_t$ denote the positions of the particles in $d$ dimensions. We will by $\hat{\bm{\Delta}}_t$ denote the statistical estimate of the (signed) separation that both particles obtain through sensing. The particles obey the Langevin dynamics
\begin{align}
     \dot {\bm{x}}_t^{(1)} &= \mu {\bm{f}}_t^{(1)}(\{\hat \Delta_t\}) +  \sqrt{2D_1}{\bm{\xi}}^{(1)}_t,\\
     \dot {\bm{x}}_t^{(2)} &= \mu {\bm{f}}_t^{(2)}(\{\hat \Delta_t\}) +  \sqrt{2D_2}{\bm{\xi}}^{(2)}_t,
\end{align}
where $\bm{\xi}^{(1,2)}$ are white noises { with zero mean and unit variance} affecting the translational motion of either particle, with diffusion coefficients $D_{1,2}$, and $\mu = 1/\gamma$ is the mobility given as the inverse friction coefficient. In the above dynamics, the steering forces ${\bm{f}}_t^{(1,2)}(\{\hat \Delta_t\})$ depend on the estimated separation, since the particles do not have access directly to the true separation. The force can in principle depend on the entire history $\{\hat {\bm{\Delta}}_t\}$ of the sensed separation.  By combining the above equations of motion, we have the following evolution of the particle separation
 \begin{equation}\label{eq:delta}    
\dot {\bm{\Delta}}_t = \mu \bm{f}_t (\{\hat {\bm{\Delta}}_t\})+ \sqrt{2D} \bm{\xi}_t,
\end{equation}
where $D = D_1+D_2$, and we defined a force $\bm{f}_t =\bm{f}_t^{(1)} -\bm{f}_t^{(2)} $. Here we have used that, in distribution, the difference between two Gaussian white noises is another Gaussian white noise. We consider linear feedback forces of the type $\bm{f}_t^{(1)} = - \kappa_1 \hat{\bm{\Delta}}_t$ and $\bm{f}_t^{(2)} =  \kappa_2 \hat{\bm{\Delta}}_t$.  The difference in sign in the definition of the forces is simply a book-keeping choice: with this sign convention, if $\kappa_1>0$, particle $1$ tries to catch up to particle 2, and evades if $\kappa_1 < 0$. If $\kappa_2>0$, and $\hat{\bm{\Delta}}_t > 0$, particle $2$ tries to catch up to particle 1 and tries to evade if $\kappa_2 < 0$. Hence, positive $\kappa_j$ correspond to particles wanting to localize the other, while negative $\kappa_j$ signify evasion. The effective force $\bm{f}_t =\bm{f}_t^{(1)} -\bm{f}_t^{(2)} $ that controls the true inter-particle separation now takes the form $ \bm{f}_t(\hat{\bm{\Delta}}) = - \kappa \hat{\bm{\Delta}}$, with $\kappa = \kappa_1+\kappa_2$.
Whenever $\kappa >0$ the mutual sensing gives rise to an effective attractive force. This can happen even if one particle chases while the other tries to evade, as long as the searcher has a larger $\kappa_j$ than the evader, or in the case of mutual attraction. When $\kappa < 0$ there is an effective repulsive force, resulting either from mutual evasion, or predator-prey-like situations where the evader is more rapid than the searcher. The resulting model is controlled by a feedback loop $\bm{\Delta}_t \to \hat{\bm{\Delta}}_t \to \bm{f}_t\to \bm{\Delta}_t$ with a strict causal ordering, where some information is lost at each stage (see Fig. \ref{fig:fig11}d).  This structure is a reflection of the fact that intelligent systems that act in response to information processing rarely are directly coupled to their environment. Rather, environmental states are sensed, and internal states capture the accessible and relevant features of the environment \cite{mcnamee2019internal}. Here, the environmental relevant feature is the inter-particle separation, and the estimate $\hat {\bm{\Delta}}_t$ represents the sensed internal state. The agents only has this internal state to base their action on, making the active response susceptible to the effects of poor information processing or sensing.

The main purpose of this paper is to show that, beyond quantitative corrections, the nature of the sensing plays a crucial role in shaping the qualitative localization behaviors. We here propose the following hierarchy of localization based on the statistics of $\bm{\Delta}_t$:
\begin{itemize}
\item \textbf{Delocalization}: no normalizable stationary distribution exists for the inter-particle separation.
\item \textbf{Weak localization}: a normalizable stationary state exists for the inter-particle separation, while its variance (and consequently any moment of higher order) diverges.
\item \textbf{Strong localization}: a normalizable stationary state exists for the inter-particle separation, with finite variance.
\end{itemize}
Under this definition, a system can possess a stationary distribution while remaining delocalized with respect to the variance. The hierarchy therefore distinguishes pointwise convergence of the probability density from rare excursions to large distances that may cause moments to diverge. As we will see, a system can exhibit strongly diffusive or even super-diffusive behavior at late times while a normalizable steady state simultaneously exists, corresponding in our terminology to a weakly localized state. 

As an example using perhaps the most obvious sensing scheme, consider the case where the particle tracks the relative separation with a Ornstein-Uhlenbeck-type noisy low-pass filter $\tau_S \dot {\hat {\bm{\Delta}}}_t = \bm{\Delta}_t-\hat{\bm{\Delta}}_t + \sqrt{2D_\text{sense}}\bm{\zeta}_t$, with sensing timescale and noise $\tau_S$ and $D_\text{sense}$ respectively. In this instance, the system is linear and Gaussian, and results in a Gaussian localized state. Hence all moments converge in time, and according to the above hierarchy the system exhibits strong localization for all sensing strategies determined by $\{\tau_S,D_\text{sense}\}$.

The above example demonstrates that in order to explore more interesting classes of localization, we should go beyond the simple Ornstein-Uhlenbeck filter. A natural way to realize a broad range of localized states is as follows. The estimate of the inter-particle separation we write as $\hat {\bm{\Delta}}_t = g_t \bm{\Delta}_t$, where the dimensionless scalar prefactor $g_t$, which can be interpreted as a signal gain, captures the quality of sensing. Rather than including Gaussian errors directly in the position estimate, we consider a Gaussian noisy gain function
\begin{align}
    g_t = q + \sqrt{2B q(1-q)} \eta_t,
\end{align}
where $q$ is a parameter that enables us to interpolate between no response at $q=0$, and perfect sensing at $q=1$. This gives rise to an estimator $\hat {\bm{\Delta}}_t$ that is subject to state-dependent noise, representing for example sensing that becomes poorer and more prone to noise when the particles are far apart. This kind of sensing emerges naturally when agents can only sense each other intermittently, in which case $q$ corresponds to the fraction of time a signal is received. A derivation from intermittent Poissonian sensing is provided in the appendix. In the absence of sensing $q\to 0$, the adaptive force vanishes and the particles undergo free diffusion, belonging to a fully delocalized state. For perfect sensing $q\to 1$, an effective harmonic-like attractive force emerges, giving rise to a state exhibiting strong localization. The sensing quality $q$ directly interpolates between these regimes.

 The resulting adaptive self-propulsion force $\bm{f}_t = - \kappa q \bm{\Delta}_t+\kappa\sqrt{2B q(1-q)}\bm{\Delta}_t\eta_t$ combined with Eq. (\ref{eq:delta}) results in the multiplicative noise process
\begin{equation}\label{eq:itostrato}
    \gamma \dot{\bm{\Delta}}_t =  - \kappa q \bm{\Delta}_t+\kappa\sqrt{2B q(1-q)}\bm{\Delta}_t\star\eta_t+\gamma\sqrt{2D}\bm{\xi}_t.
\end{equation}
{Note, however, that in this approach we cannot determine the type of stochastic product, here explicitly indicated by $\star$, and one has to deal with the It\^{o}-Stratonovich dilemma. In the It\^{o} convention $\star =\cdot$, the noise amplitude is evaluated at the beginning of a time interval when integrating over a small time window, whereas in the Stratonovich convention $\star =\circ$, it is evaluated at the midpoint. The choice of convention generally changes the dynamics through additional drift terms, often referred to as spurious drift terms \cite{lau2007state}. Rather than simply choosing a convention arbitrarily, this dilemma can often be easily resolved by considering a physically reasonable finite-correlation time version of the dynamics, for which no spurious drift arises when converting between the It\^{o} and Stratonovich interpretations. Taking the zero correlation time limit with care allows us to determine the suitable convention.} This procedure is carried out in detail in the appendix, based on a regularization where the agents have finite memory time that is subsequently taken to zero. The resulting Fokker-Planck equation, obtained using perturbation techniques for small memory times, takes the form $ \partial_t \overline{\rho}_0  = - \partial_i J_i$, with current $J_i = -\partial_j \mathcal{D}_{ij}\overline{\rho}_0   -\mu \kappa q \Delta_i \overline{\rho}_0  $ where the diffusion tensor reads $ \mathcal{D}_{ij} =  D\delta_{ij}  +      (\mu   \kappa)^2 B q(1-q)  \Delta_i \Delta_j $. This Corresponds to an Ito convention for the stochastic product $\star$. Since the system is rotationally symmetric, we may define $r = |\bm{\Delta}|$ and write the resulting Fokker-Planck equation in radial form
\begin{align}
\partial_t\overline{\rho}_0
=-\frac{\partial_r}{r^{d-1}}
\left[
r^{d-1}\left(\mathcal{A}_r(r)\overline{\rho}_0 - \mathcal{D}_r(r)
\partial_r\overline{\rho}_0
\right)\right],
\end{align}
where the radial drift coefficient and diffusion coefficient was defined as
\begin{align}
\mathcal{A}_r(r) &=-\mu \kappa qr
-(d+1)\frac{1}{2}\mathcal{D}'_r(r),\label{eq:drift}\\
\mathcal{D}_r(r)
&=D+(\mu\kappa)^2Bq(1-q)r^2.
\end{align}
We note that $\overline{\rho}_0(r,t)$ is the volumetric probability density expressed in terms of the radial coordinate $r$. Consequently, normalization and moment calculations must account for the radial volume element $S_{d-1}r^{d-1}dr$. Importantly, we see that there is a negative radial drift due to the gradient in diffusion coefficient. This is a direct consequence of sensing, originating in the fact that when particles are far apart noise increases, as indicated by the multiplicative noise. This increase in noise induces the effective attractions, similar to thermophoresis.

From the above Fokker-Planck equation, the moments can easily be found by multiplication by $r^{d-1+n}$ and integrating. This results in a moment hierarchy $\frac{d}{dt}{ \langle r^n\rangle}  = -\lambda_n \langle r^n\rangle + D n(d+n-2)\langle r^{n-2}\rangle$, where $\lambda_n = n\mu \kappa q [1-(n-1)\mu\kappa B (1-q)]$. Assuming a process initialized at $\bm{\Delta}_0=\bm{f}_0=0$, which is not crucial since we are mainly concerned with the stationary state, we find the second moment, or \emph{tracking variance}, given explicitly by 
\begin{equation}\label{eq:tau_relax}
    \langle r^2\rangle = \frac{2dD}{\lambda_2}\left( 1-e^{-\lambda_2 t}\right)\:, \lambda_2 = 2\mu\kappa q\left[1-\mu \kappa B (1-q)\right].
\end{equation}
At early times, the behavior is purely diffusive with $ \langle r^2\rangle = 2dDt$. At this stage the agent has not yet had time to respond to the information processing, which enters at second order in time. Whether or not a finite steady state tracking variance exists depends on the sensing quality $q$. Crucially, finite tracking variance only takes place in regions of parameter space where $1-\mu \kappa B(1-q)\geq 0$. Re-arranging we find that the quality of the sensing must satisfy
\begin{equation}\label{eq:q2}
    q > q_*^{(2)} \equiv1-\frac{1}{\mu \kappa  B}.
\end{equation}
Only sufficiently high-quality sensing $1 > q > q_*^{(2)}$ gives rise to a finite tracking error, while for poor sensing $0\leq q< q_*^{(2)}$ it is ill-defined. Indeed, when $q < q_*^{(2)}$ the tracking variance grows exponentially rather than converging. Exactly at the critical sensing quality $q=q_*^{(2)}$, the tracking variance remains purely diffusive at all times $\langle r^2 \rangle = 2dDt$.

\begin{figure}
    \centering
    \includegraphics[width=\columnwidth]{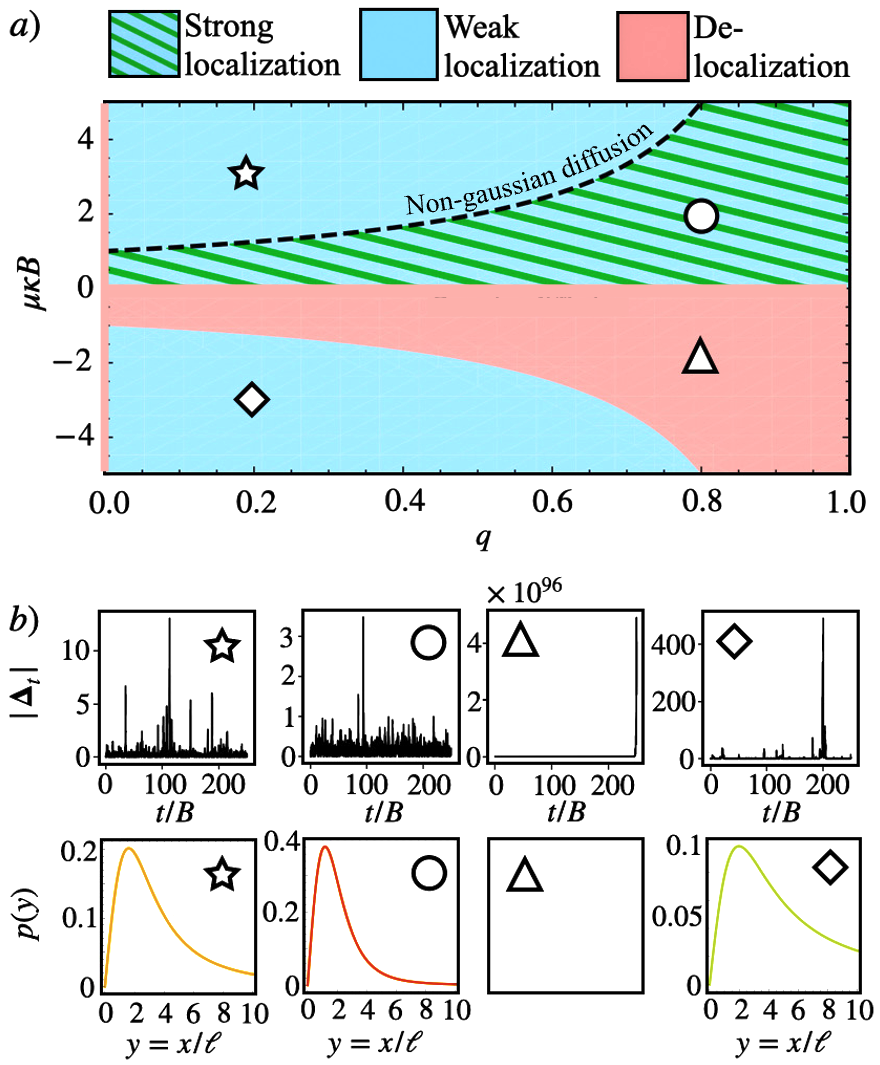}
    \caption{a)  Phase diagram showing the various localization behaviors as a function of sensing quality $q$ and dimensionless interaction strength $\mu\kappa B$: strong localization in blue/green hatched region, weak localization in blue, and delocalized states in red. The dashed line indicates transitions out of the strongly localized region, at which free diffusive behavior is recovered. b) Time-series of the particle separation for selected points in the phase diagram, along with the associated theoretically predicted steady states. Here we have plotted the true density over $r$, defined as $S_{d-1} r^{d-1} \overline{\rho}_0(r)$, with $\overline{\rho}_0(r)$ given by Eq. (\ref{eq:ss}). }
    \label{fig:regions}
\end{figure}

We can also readily find the steady state of the above Fokker-Planck equation, obtained by setting $\partial_t \overline{\rho}_0 =0$. This results in 
\begin{align}
\partial_r\overline{\rho}_0 = - \frac{\mu \kappa qr
+(d+1)\frac{1}{2}\mathcal{D}'_r(r)}{\mathcal{D}_r(r)} \overline{\rho}_0. 
\end{align}
Since the mapping $r\to \mathcal{D}(r)$ is injective over positive $r$, we transform to coordinates that uses $u =\log \mathcal{D}$ as integration variable, which simplifies the equation to $\partial_u \log \rho_0 = -[\frac{d+1}{2}+\frac{1}{2\mu \kappa B (1-q)}]$
which can be explicitly integrated. This gives a steady state of the form
\begin{equation}\label{eq:ss}
    \overline{\rho}_0(r) = \mathcal{N} \left[1 +  q(1-q)\frac{r^2}{\ell^2} \right]^{-\alpha/2} ,\:\ell = \sqrt{\frac{D} {(\kappa\mu)^2 B }}
\end{equation}
where we defined the exponent
\begin{equation}
    \alpha = d+1 +\frac{1}{\mu \kappa B (1-q)},
\end{equation}
and $\mathcal{N}$ is a normalization constant that will depend on spatial dimension.  This steady state takes the form of a Student's t-distribution \cite{ahsanullah2014normal}, where the sensing quality determines the tail exponent. Notice that when normalizing, when including the geometric factors of the sphere in dimension $d-1$, the integrand scales as $r^{d-1-\alpha}$, and convergence is achieved only if $d-1-\alpha < -1$, i.e., when $\alpha > d$. This can be written
\begin{equation}\label{eq:ineq_norm}
    1 +\frac{1}{\mu \kappa B (1-q)}>0.
\end{equation}
Just like the inequality governing the convergence of the tracking variance, it is independent of spatial dimension $d$. Eq. (\ref{eq:ineq_norm}) and Eq. (\ref{eq:q2}) allows us to plot a phase diagram of localization behaviors, valid in any dimension, as in shown in Fig. (\ref{fig:regions}a). Here the green/blue hatched region indicates strong localization, where in addition to the steady state, the second moment remains finite asymptotically. This happens for positive $\kappa$, meaning particles that mutually want to localize or a predator-prey scenario where the predator is fastest. The red region indicates delocalized states. This takes place either along the $q=0$ line, or at negative $\kappa$. The former indicates poor sensing, in which case the two particles diffuse freely with no knowledge of each other, while the delocalized region for finite $q$ and $\kappa < 0$ corresponds to particles either mutually evading each other or a predator-prey situation where the evading particle is fastest. The blue regions indicate weak localization, where a steady state exists but the power-law tail is such that the second moment diverges. For any sensing quality, for positive net attractive strength $\kappa$, the steady state always exists. { On the transition line between weak and strong localization (dashed line in Fig \ref{fig:regions}a) the tracking variance is purely diffusive, even though the density approaches a Student's t-distribution. Hence this transition line displays non-Gaussian diffusion \cite{chechkin2017brownian}.} Interestingly, in the net repulsive regime $\kappa < 0$, a weakly localized state may exist for sufficiently negative $\kappa$ and sufficiently small sensing qualities. This is a noise-induced steady state, originating in the effective radially attracting force seen in the drift term Eq. (\ref{eq:drift}). For sufficiently small sensing quality, the noise in the dynamics coming from the sensing is large enough and grows with inter-particle separation, effectively acting as a net attractive force. Hence even particles that wish to mutually evade each other can form a weakly localized state if their sensing is poor. In the evading $\kappa < 0$ regime, sufficiently high sensing quality always results in delocalized states. This behavior can also be seen from the time-series of the particle separation $r_t = |\bm{\Delta}_t|$, shown in Fig. (\ref{fig:regions}b). Time-series and associated theoretical steady state is shown for the points in the phase plot  Fig. (\ref{fig:regions}a) indicated by the star, circle, triangle and diamond. While both weak and strong localization for net positive attractions are characterized by many fluctuations near $r_t =0$ with rare but moderate excursions, the delocalized state shows an exponentially diverging particle separation. The weakly localized state appearing at $\kappa < 0$ shows a much more dramatic intermittent behavior, whereby  the sensing-noise-induced attractive forces keep the particles localized for large periods of time, but large intermittent bursts of evasion takes place, contributing to the far tail of the distribution. Overall, this striking difference in localization behaviors arise simply from the Poissonian (intermittent), rather than Gaussian, nature of sensing.

%%%%%%%%%%%%%%%%%%%%%%%%%%%%%%%%%
%%%%%%%%%%%%%%%%%%%%%%%%%%%%%%%%%
\textit{Conclusion} ---
 We have demonstrated that the nature of finite-accuracy sensing can significantly alter the dynamics of intelligent active particles with { non-reciprocal} interactions. By considering intermittent, Poissonian sensing, we uncover a rich phase diagram of localization behaviors, including a transition between weak and strong localization as the tails of the particle separation distribution become sufficiently heavy. At this transition, relaxation rates vanish and the dynamics become normally diffusive, revealing a critical slowing down controlled by sensing accuracy. Perhaps more surprisingly, we find that poor sensing can induce localization even in the presence of net repulsive interactions: sensing-induced fluctuations generate an effective attractive drift that stabilizes the dynamics, albeit with pronounced intermittent excursions that produce heavy-tailed steady-state distributions.

Overall, our results highlight that the statistical nature of sensing is not merely a detail leading to quantitative corrections, but a fundamental physical ingredient qualitatively shaping search-and-evasion dynamics. This underscores the importance of treating the internal states and stochastic processes associated with sensing on an equal footing with more conventional physical ingredients, such as forces and torques, when developing models of intelligent matter.

\acknowledgements

K. S. O and H. L acknowledge support by the Deutsche Forschungsgemeinschaft within the Project No. 572589640. M. T acknowledges financial support by JSPS KAKENHI Grant No. JP24H01485 and by JSPS International Joint Research Program (JRPs with DFG) Number JPJSJRP20261608.

\appendix
\section{Microscopic sensing model}

We imagine an active particle equipped with a sensor that only intermittently detects the separation to the target. This intermittency could be caused for instance by a disordered environment with limited access to target information, or be due to inherent imperfections in the sensing itself.
The underlying switching mechanism between observed and unobserved is described by a Poissonian switching process. Let $S_t$ be the binary variable that switches from detected $(S_t=1)$ and undetected $(S_t=0)$, with the transition from $0\to1$ taking place with rate $\lambda_{0\to 1}$ and the reverse transition with rate $\lambda_{1\to 0}$. We assume that the particle time-averages the received signal
\begin{equation}
    \overline{S}_t = \frac{1}{\mathcal{T}}\int_t^{t+\mathcal{T}} dt' S_{t'}.
\end{equation}
over some window $\mathcal{T}$.
Using basic properties of the Poisson process, we have the following mean and variance
\begin{align}
    &\langle  \overline{S}_{}\rangle =\frac{\lambda_{0\to 1}}{\lambda_{0\to 1}+\lambda_{1\to 0}}\equiv q , \\
    &\text{Var}( \overline{S}_{t}) =\frac{1}{\mathcal{T}^2}\int_t^{t+\mathcal{T}} dt_1 dt_2 \frac{\lambda_{0\to 1} \lambda_{1\to 0}}{\lambda_{0\to 1}+\lambda_{1\to 0}} e^{-\frac{|t_1-t_2|}{\tau_c}},
\end{align}
where we used that the Poisson process has exponential covariance. For small correlation times, i.e., rapid switching, we find
\begin{equation}
    \text{Var}( \overline{S}_{t}) = \frac{2\tau_c}{\mathcal{T}} q(1-q),
\end{equation}
 The agents senses an inter-particle separation that is time-averaged over a time window $\mathcal{T}$
\begin{equation}
    \hat{\bm{\Delta}}_t = \frac{1}{\mathcal{T}}\int_t^{t+\mathcal{T}} dt' S_{t'} \bm{\Delta}_{t'}\approx  \bm{\Delta}_{t} \overline{S}_t ,
\end{equation}
valid when the particle separation changes slowly compared to the sensing timescales. We see that the gain function in the main text can be interpreted as a Gaussian limit of this model of intermittent detection, with $g_t \approx\overline{S}_{t}$. In this situation, the sensing quality $q$ governs the fraction of time the sensor detects the target separation, while the sensing noise $B$ is related to the coarse-grained observation window $\mathcal{T}$ and the underlying switching rates.

\section{Moments under finite memory time}

We assume that, physically, the agents adapt their forces to a short but finite-time sensing period, which we can model with a simple exponential memory kernel
\begin{equation}
    f_t(\{\hat {\bm{\Delta}}_t\}) = -\int_0^t dt' \hat {\bm{\Delta}}_{t'} \mathcal{K}(t-t')\:,\: \mathcal{K}(t-t')= \frac{\kappa}{\tau} e^{-(t-t')/\tau} .
\end{equation}
 Combining the sensing rules and equations of motion from the main text, we have the following coupled equations of motion
\begin{align}
     \dot {\bm{\Delta}}_t &= \mu \bm{f}_t +  \sqrt{2D} \bm{\xi}_t, \label{eq:x}\\
    \dot {\bm{f}}_t &= -\frac{(\bm{f}_t+\kappa q \bm{\Delta}_t)}{\tau} + \frac{\kappa}{\tau}\sqrt{2Bq(1-q)} \bm{\Delta_t} \eta_t. \label{eq:f}
\end{align}
The associated Fokker-Planck equation takes the form
\begin{align}
    \partial_t p &= - \mu \bm{f}\cdot \nabla_{\bm{\Delta}} p +  D\nabla_{\bm{\Delta}}^2 p+\nabla_{\bm{f}} \cdot \left [ \frac{\bm{f}+\kappa q \bm{\Delta}}{\tau} p\right] \nonumber\\
    &+\frac{\kappa^2 B q(1-q)}{\tau^2} \nabla_{\bm{f}}\cdot (\bm{\Delta} [\bm{\Delta}\cdot \nabla_{\bm{f}}] p),
\end{align}
Calculating moments, obtained simply by multiplication of these equations by $\Delta,f,\Delta^2$ and $f^2$ and integrating, results in the closed set of differential equations:

\begin{align}
    \partial_t \langle \bm{\Delta}\rangle &= \mu \langle \bm{f} \rangle, \label{eq:dtx} \\
    \partial_t\langle \bm{f} \rangle &=-\frac{\langle \bm{f} \rangle + \kappa q\langle \bm{\Delta} \rangle}{\tau},  \label{eq:dtf}\\
    \partial_t \langle \bm{\Delta}^2\rangle &= 2dD + 2\mu \langle \bm{f}\cdot \bm{\Delta} \rangle ,\label{eq:dtx2} \\
    \partial_t \langle \bm{f}\cdot \bm{\Delta} \rangle &= \mu \langle \bm{f}^2\rangle -\frac{1}{\tau}\langle \bm{f}\cdot \bm{\Delta}\rangle-\frac{\kappa q}{\tau}\langle \bm{\Delta}^2 \rangle, \label{eq:dtfx}\\
    \partial_t \langle \bm{f}^2 \rangle &= \frac{2\kappa^2 Bq(1-q)}{\tau^2}\langle \bm{\Delta}^2\rangle-\frac{2}{\tau}\langle \bm{f}^2 \rangle-\frac{2\kappa q}{\tau} \langle \bm{f}\cdot \bm{\Delta} \rangle.
\end{align}
To solve the above equations, it is useful to consider their Laplace transformed versions. Using the fact that $\widetilde{\partial_t f(t)}= s \tilde f(s) - f(0)$, and assuming that both the position and force initially start at zero, one finds

\begin{align}
    s \widetilde{ \langle \bm{\Delta}\rangle} &= \mu \widetilde{\langle \bm{f} \rangle}, \\
   s \widetilde{\langle \bm{f} \rangle} &=-\frac{\widetilde{\langle \bm{f} \rangle }+ \kappa q\widetilde{\langle \bm{\Delta} \rangle}}{\tau}, \\
    s \widetilde{\langle \bm{\Delta}^2\rangle} &= \frac{2dD}{s} + 2\mu \widetilde{\langle \bm{f}\cdot \bm{\Delta}\rangle},\\
    s \widetilde{ \langle \bm{f}\cdot \bm{\Delta}\rangle} &= \mu \widetilde{\langle \bm{f}^2\rangle} -\frac{1}{\tau}\widetilde{\langle \bm{f}\cdot \bm{\Delta}\rangle} -\frac{\kappa q}{\tau}  \widetilde{ \langle \bm{\Delta}^2 \rangle },\\
    s \widetilde{ \langle \bm{f}^2 \rangle} &= \frac{2\kappa^2 Bq(1-q)}{\tau^2} \widetilde{\langle \bm{\Delta}^2\rangle} -\frac{2}{\tau} \widetilde{\langle \bm{f}^2 \rangle}-\frac{2\kappa q}{\tau} \widetilde{\langle \bm{f}\cdot \bm{\Delta} \rangle}.
\end{align}
This closed set of algebraic equations can be solved exactly for any of the moments. For the second moment, we find

\begin{equation}
\widetilde{\langle \bm{\Delta}^2\rangle}
=
\frac{
2dD\left[
s^2+\frac{3}{\tau}s
+\frac{2}{\tau^2}
+\frac{2\mu\kappa q}{\tau}
\right]
}{
s\left(
s^3+c_2s^2+c_1s+c_0
\right)
},
\label{eq:x2_laplace_2}
\end{equation}
with
\begin{align}
c_0 &= \frac{4\mu\kappa q}{\tau^2}
-\frac{4\mu^2\kappa^2 B q(1-q)}{\tau^2}, \\
c_1 &= \frac{2}{\tau^2}
+\frac{4\mu\kappa q}{\tau}\:\:\:,\:\: c_2 = \frac{3}{\tau}.
\end{align}
When we take the $\tau\to 0$ limit, we keep only the leading-order $\tau^{-2}$ scaling terms in the above coefficients. This leads to
 \begin{equation}
\widetilde{\langle \bm{\Delta}^2\rangle}
=
\frac{
2dD
}{
s\left[
s+ 2\mu\kappa q-2\mu^2\kappa^2 B q(1-q)
\right]
},
\label{eq:x2_laplace}
\end{equation}
which is explicitly solved by 
\begin{equation}
    \langle \bm{\Delta}^2_t\rangle = \frac{2dD}{\lambda}\left( 1-e^{-\lambda t}\right)
\end{equation}
where we defined 
\begin{equation}
    \lambda = 2\mu\kappa q\left[1-\mu \kappa B (1-q)\right]
\end{equation}
which was reported in the main text.

\section{Multiplicative noise limit}
We here detail the perturbative approach that enables us to identify the correct Fokker-Planck description in the multiplicative noise limit. We perform a systematic expansion in small force adaptation times $\tau$. The first step in any such perturbative approach is to identify variables that themselves have no $\tau$-scaling, and replace them with scale insensitive ones. From the variance calculated above, we already know that as $\tau\to 0$, the variable $\bm{\Delta}\sim O(1)$. However, as is seen for example from the stationary solution of Eq. (\ref{eq:dtfx}), $\langle \bm{f}^2\rangle \sim \tau^{-1}$ and hence $\bm{f}\sim \tau^{-1/2}$. We therefore define a scaled variable $\bm{z} = \sqrt{\tau} \bm{f}\sim O(1)$. We also for simplicity write $\epsilon = \sqrt{\tau}$. Using the density transformation rules we find that the density $\rho(\bm{\Delta},\bm{z})$ of the new variables is related to the original by
\begin{equation}
    \rho(\bm{\Delta},\bm{z}) = \frac{1}{\epsilon^n} p(\bm{\Delta},\bm{z}/\epsilon).
\end{equation}
Hence the Fokker-Planck equation becomes
\begin{align}
    \partial_t \rho &= - \frac{\mu}{\epsilon} z_i \partial_i \rho +  D\partial^2 \rho 
    +\frac{1}{\epsilon^2}d_i [z_i\rho] \\
    &+\frac{\kappa q}{\epsilon}\Delta_i d_i\rho  +\frac{\kappa^2 B q(1-q)}{\epsilon^2}   \Delta_i \Delta_j d_id_j \rho, \nonumber
\end{align}
Here we use the summation convention where we sum over repeated indices. We used $\partial_j$ and $d_j$ to denote derivatives with respect to $\Delta_j$ and $z_j$ respectively. 

Expanding $\rho = \rho_0 + \epsilon \rho_1 +\epsilon^2 \rho_2$ and inserting this ansatz we can identify matching orders in $\epsilon$. Combining the $O(1)$ terms and integrating over $z$ gives
\begin{equation}\label{eq:intereq}
    \partial_t \overline{\rho}_0 = D\partial^2  \overline{\rho}_0 - \mu  \partial_i    \int d\bm{z} \: z_i  \rho_1(\bm{\Delta},\bm{z}) ,
\end{equation}
where boundary terms have been set to zero in the $\bm{z}$-integration, and where $\overline{\rho}_0$ is the marginal density of the inter-particle separation only. The $O(\epsilon^{-1})$ terms give
\begin{align}
    \mu z_i  \partial_i \rho_0 &- \kappa q \Delta_i d_i \rho_0 =   d_i \left [ z_i \rho_1 \right] \\
    &+ \kappa^2 B q(1-q) \Delta_i \Delta_j d_id_j \rho_1.\nonumber
\end{align}
We now multiply by $z_k$ and integrate over $\bm{z}$. Integrating by parts results in
\begin{align}
 \int d\bm{z}    z_k \rho_1   = -  \mu \partial_i  \int d\bm{z} z_i z_k  \rho_0 -  \kappa q \Delta_k  \overline{\rho}_0 
\end{align}
This is exactly the term we need for the time-evolution equation for $\partial_t \rho_0$ above. To use this, we need the second $\bm{z}$ moment calculated using $\rho_0$. This we can find by looking at the $O(\epsilon^{-2})$ terms in the expansion, which give
\begin{equation}
    z_k \rho_0 + \kappa^2 B q(1-q)  \Delta_k \Delta_j d_j \rho_0= 0.
\end{equation}
 Multiplying with $z_i$ and integrating gives
 \begin{equation}
    \int d\bm{z} z_i z_k \rho_0 - \kappa^2 B q(1-q)  \Delta_k \Delta_i   \overline{\rho}_0= 0.
\end{equation}
Hence
\begin{align}
 \int d\bm{z}    z_k \rho_1   =  - \mu   \kappa^2 B q(1-q)  \partial_i[\Delta_k \Delta_i   \overline{\rho}_0]-  \kappa q \Delta_k  \overline{\rho}_0 
\end{align}
Combining with the evolution equation for $\overline{\rho}_0$ we arrive at

\begin{equation}\label{eq:intereq}
    \partial_t \overline{\rho}_0 = \partial_i  \partial_j \left[\mathcal{D}_{ij}  \overline{\rho}_0  \right] +\left[  \mu \kappa q \partial_i  \Delta_i  \overline{\rho}_0  \right],
\end{equation}
where we defined the diffusion tensor
\begin{equation}
    \mathcal{D}_{ij} =  D\delta_{ij}  +      (\mu   \kappa)^2 B q(1-q)  \Delta_i \Delta_j .
\end{equation}
We note that this corresponds to using an It\^{o} convention in Eq. (\ref{eq:itostrato}), rather than the perhaps more physically expected Stratonovich convention. We note that since the noise originating in intermittent sensing acts only parallel to the inter-particle separation, the effective diffusion tensor has an anisotropic contribution when expressed in Cartesian coordinates. Yet, it is rotationally symmetric in the tensorial sense $\mathcal{D}(\mathcal{R}\bm{\Delta}) =\mathcal{R}\mathcal{D}(\bm{\Delta})\mathcal{R}^T$ for any rotation $\mathcal{R}$. Defining $r = |\bm{\Delta}|$, we can write the Fokker-Planck equation in radial form, resulting in

\begin{equation}
\begin{aligned}
\partial_t\overline{\rho}_0
={}&-\frac{1}{r^{d-1}}\partial_r
\left[
r^{d-1}a_{\mathrm{eff}}(r)\overline{\rho}_0
\right]\\
&+\frac{1}{r^{d-1}}\partial_r
\left[
r^{d-1}\mathcal{D}_r(r)
\partial_r\overline{\rho}_0
\right],
\end{aligned}
\end{equation}
where
\begin{equation}
\begin{aligned}
\mathcal{D}_r(r)
&=D+(\mu\kappa)^2Bq(1-q)r^2,\\
a_{\mathrm{eff}}(r)
&=-\mu \kappa qr
-(d+1)\frac{1}{2}\mathcal{D}'_r(r).
\end{aligned}
\end{equation}
as was stated in the main text.

%\section*{References}
%\bibliography{refs.bib}

%apsrev4-2.bst 2019-01-14 (MD) hand-edited version of apsrev4-1.bst
%Control: key (0)
%Control: author (8) initials jnrlst
%Control: editor formatted (1) identically to author
%Control: production of article title (0) allowed
%Control: page (0) single
%Control: year (1) truncated
%Control: production of eprint (0) enabled
%

\end{document}